\documentclass[12pt]{iopart}

\usepackage{graphicx}
\usepackage[dvipsnames]{xcolor}
\usepackage{iopams}
\usepackage{amssymb}
\usepackage{appendix}
\usepackage{soul}
\usepackage{hyperref}
\begin{document}

\title[]{Nonlinear sources of single photons at near-visible wavelengths using small cross-section silicon nitride waveguides}


\author{Matteo Sanna$^{1,*}$, Alessio Baldazzi$^1$, Nicolò Broseghini$^{1,**}$, Gioele Piccoli$^2$, Elena Nieto Hernández$^2$, Mher Ghulinyan$^2$, Stefano Azzini$^1$, Lorenzo Pavesi$^1$}

\address{$^1$Nanoscience Laboratory, Department of Physics, University of Trento, via Sommarive 14, 38123, Trento, Italy}
\address{$^2$Centre for Sensors and Devices, Fondazione Bruno Kessler, via Sommarive 18, 38123, Trento, Italy}
\address{$^*$Current address: Rotonium srl, Padova, Italy}
\address{$^{**}$Current address: Sony EUTDC, Trento, Italy}
\ead{stefano.azzini@unitn.it}
\vspace{10pt}
\begin{indented}
\item[]Last update: 09 December 2026
\end{indented}

\begin{abstract}
We demonstrate the generation of correlated photon pairs at near-visible wavelengths around 780 nm via spontaneous four-wave mixing in 140 nm-thick silicon nitride waveguides fabricated by low-pressure chemical vapour deposition and patterned by optical lithography. We compare
a spiral waveguide and a racetrack microresonator fabricated
on the same chip. The microresonator, featuring a loaded quality factor of approximately $3.65 \times 10^4$, achieves an on-chip pair generation rate of approximately 1 MHz at a coupled pump power of 8.6 mW, corresponding to a maximum coincidence-to-accidental ratio of about 2.4. At a coupled pump power of ca. 5.5 mW, we measure a heralded second-order autocorrelation function at zero delay of about $0.7$, demonstrating a clear anti-bunching regime. This work assesses near-visible generation of single photons in small cross-section silicon nitride waveguides. Under the investigated conditions, residual pump-laser emission, rather than Raman scattering in the material, is identified as the dominant limit to performance, highlighting pump spectral purity and filtering as crucial aspects for future improvements.
\end{abstract}

%
%
%
%
%

\section{Introduction}

Integrated photonics has become one of the most promising platforms for the development of compact and stable quantum technologies that can satisfy the size, weight, power, and cost (SWaP-C) requirements typically sought for several applications \cite{Wang2020}. In this regard, chip-scale quantum light sources based on spontaneous nonlinear optical processes offer greater flexibility than sources based on single quantum emitters \cite{Esmann2024,Uppu2021}, as the same platform can generate either entangled photon pairs or high-quality heralded single photons, while the source itself typically operates at ambient temperature and pressure, without requiring cryogenic or vacuum infrastructures \cite{Moody2020}. The vast majority of these integrated photon pair sources have been demonstrated on material platforms such as silicon (Si) \cite{Azzini2012,Silverstone2014,Signorini2021}, silicon nitride (SiN) \cite{Imany2018,Lu2019}, lithium niobate \cite{Jie2020,Kuttner2026}, different III-V semiconductors compounds \cite{Lanco2006,Boitier2014,Kumar2019,Steiner2021,Akin2024} and high-index doped silica glass \cite{Reimer2014,Kues2017}. This has typically been done at telecom wavelengths, where photons can be sent over standard optical fibers with the lowest propagation losses, crucial to preserve fragile quantum states in the construction of a large quantum network infrastructure \cite{Talcott2026}.

The on-chip nonlinear generation of quantum light at visible to near-infrared wavelengths has been largely unexplored so far, although this spectral region is particularly interesting for photonic quantum technologies. One motivation is the prospect of building integrated quantum photonic devices with on-chip waveguide-coupled single-photon detectors operating at room temperature using Si-based single-photon avalanche diodes (SPADs), a mature technology that has already found application even in consumer electronics for imaging, augmented reality, sensing, and LiDAR \cite{SONYsensor,SONYsmartphones}. The most critical aspect is the efficient coupling of light from a transparent waveguide to an absorbing silicon layer. This issue has been recently addressed by realizing Si SPADs in the epitaxial silicon beneath a SiN-based photonic layer \cite{Bernard2022} and by developing a top-down approach to evanescently couple light from the waveguides to the SPADs \cite{Ghulinyan2015}, 
with a measured coupling efficiency of about 80\% \cite{Acerbi2024}.
These results are very promising for the development of a fully integrated photonic quantum platform working at ambient conditions \cite{Sanna2024_2}. Another motivation is related to the fact that many atomic transitions, exploited in e.g. quantum memory hardware, occur in the visible to near-infrared spectral region.
Quantum memories are key components of memory-based quantum repeaters, where they synchronize probabilistic entanglement-generation events and enable entanglement swapping over long distances, thereby supporting the distribution of quantum information for quantum communication as well as distributed quantum computing and sensing \cite{Briegel1998,Kimble2008,Sangouard2011,Wehner2018}.
Building such large-scale quantum networks using memory-based quantum repeaters requires the total communication distance to be divided into shorter elementary links. Once entanglement has been established across one link, it must be stored while entanglement generation is attempted across the neighbouring links, before the links can be connected through entanglement swapping \cite{Sangouard2011,Azuma2023}. Unlike bulky optical setups, integrated photonics has already been reported to offer advantages in terms of scalability and stability \cite{Knollmann2024}, as well as storage time and efficiency \cite{Rakonjac2022}. Moreover, photonic integrated circuits (PICs) feature the tantalizing opportunity of replacing free-space optical cavities with engineered integrated quantum light sources with emission matching the spectral properties of atomic-trapped or solid-state ions used for the quantum memory \cite{DuranGomez2024}. Finally, a third motivation comes from satellite-based quantum communications, providing a route toward quantum networks spanning global distances \cite{Yin2017,Lu2022}. For fixed transmitter and receiver apertures, operation at shorter wavelengths can reduce diffraction losses and improve photon collection efficiency, making the near-visible range attractive for satellite-to-ground quantum links. Furthermore, the stringent SWaP constraints typical of spaceborne payloads motivate the development of integrated quantum light sources, in order to have compact devices, in contrast to the demonstrations reported so far \cite{Yin2017,Lu2022}. A significant step in this direction has very recently been reported, demonstrating a high-brightness and narrowband SiN nonlinear source of near-visible single photons explicitly developed with satellite quantum links in mind \cite{Luo2026}.

In the quest for extending integrated nonlinear quantum light sources toward the visible spectrum, silicon nitride represents a viable candidate. 
SiN comes with a few advantages. Indeed, it is CMOS-compatible and characterized by low material and propagation loss (as low as 1 dB/m for a wafer-scale thick-core process \cite{Liu2021}). Its small thermo-optic coefficient (approximately $2.45 \times 10^{-5}$ K$^{-1}$ for stoichiometric SiN, grown by low pressure chemical vapor deposition (LPCVD), near room-temperature and at telecom wavelengths \cite{Arbabi2013,Lipkowitz2026}) is also responsible for low thermal crosstalk and favors thermal stability. Despite this might require more electrical power consumption when thermal phase shifters are used, much more efficient phase-control solutions are already available \cite{Everhardt2022}. A major disadvantage, however, is related to a relatively small third-order nonlinear susceptibility. Indeed, the generation of photon pairs and heralded single photons from centrosymmetric transparent materials such as SiN typically relies on spontaneous four wave mixing (SFWM) \cite{Caspani2017}, a third order nonlinear optical process in which e.g. 2 pump photons scatter into a signal and an idler photon, satisfying energy and momentum conservation conditions \cite{Helt2012,Quesada2022}. LPCVD-grown SiN typically features a nonlinear refractive index of about $2 \times 10^{-19}$ m$^2$/W at telecom wavelengths \cite{Ikeda2008,Kruckel2017,Lacava2017}, one order of magnitude smaller than Si \cite{Bristow2007}. However, in terms of photon pair generation efficiency, this can be compensated by the use of ultra-high quality resonant structures, made possible by the very low propagation losses recently demonstrated \cite{Pfeiffer2018,Liu2021}, and the refractive index contrast smaller than Si, which reduces the roughness-induced scattering loss contribution. In addition, SiN features a bandgap of ca. 5 eV which makes two-photon absorption processes of no relevance. Advancements of SiN integrated photonics at near-visible wavelengths have continued with the first reports of integrated photon pair sources \cite{Cernansky2018} as well as basic components for PICs \cite{Smith2023, Sanna2024_1}. Over the past 10 years several nonlinear sources of photon pairs on SiN chips have been reported at near-infrared wavelengths, either from waveguides \cite{Zhang2016} or microrings \cite{Samara2019, Vaidya2020, Yin2021}. In contrast, extending these sources toward the visible range poses additional challenges. An early demonstration of SFWM-based photon-pair generation with both photons in the near-visible range employed a SiN microring resonator \cite{Cernansky2018}. Widely non-degenerate visible-telecom pairs, with only one photon in the visible, have been generated in dispersion-engineered SiN microrings \cite{Lu2019}. Only very recently, a high-purity heralded single-photon source of time-energy entangled photon pairs around 780 nm using dispersion-engineered SiN microring resonators has been reported \cite{Luo2026}. Indeed, experiments in the near-visible range require a particularly careful suppression of uncorrelated background photons. Two relevant contributions are material-related emission and residual noise from the pump laser. The first contribution is of intrinsic origin: nonlinear light emission from amorphous SiN material is plagued with background radiation noise \cite{Dhakal2017}, which can be associated to material fluorescence \cite{Tyndall2021} and spontaneous Raman scattering \cite{Zhang2016,Samara2019,Cernansky2018}. A thorough investigation of this last effect suggested to attribute it to fundamental thermodynamic fluctuations \cite{LeThomas2018}. The second contribution instead is related to the unavailability, in this spectral range, of the same grade of light sources and filters available at telecom wavelengths, contributing to make the experiment more challenging. An efficient rejection of residual pump photons places stringent demands on both the spectral cleaning of the pump before the chip and the filtering stages preceding single-photon detection. The importance of these measures is well illustrated by the dedicated pump-cleaning and multi-stage filtering arrangement employed in \cite{Luo2026} to achieve high-level performances. As we discuss below, residual pump laser light at the signal and idler wavelengths is identified as the dominant background contribution in our experiments. This noise limits the coincidence-to-accidental ratio (CAR) and the achievable suppression of multiphoton events, as quantified by the heralded second-order autocorrelation function at zero delay, $g_h^{(2)}(0)$.

In this work we report on the performance of thin SiN waveguiding structures for the generation of photon pairs and heralded photons around 780 nm. We compare a 1.5 cm-long spiral waveguide with a 20 $\mu$m-radius racetrack resonator in all-pass filter configuration. The main contributions of this work are: (i) a direct comparison between a resonant and a non-resonant SFWM source realized on the same chip, with the same waveguide cross-section, and measured with the same setup; (ii) the first demonstration, to the best of our knowledge, of photon pair generation at near-visible wavelengths via SFWM in a SiN waveguide; (iii) one of the very first measurements of the heralded second-order autocorrelation function of a near-visible SiN source, complementing the coincidence measurements of \cite{Cernansky2018} and the recent heralded-photon characterization reported in \cite{Luo2026}; (iv) a quantitative analysis of the origin of the uncorrelated background noise that limits the CAR, based on the power scaling of the single count rates and on waveguide-enhanced confocal spectroscopy.
The paper is organized as follows: in section \ref{results}, the results of the fabrication, linear characterization and nonlinear experiments are presented and discussed; in section \ref{concl}, a wrap-up discussion of the results is reported and conclusions are drawn; in \ref{app}, a detailed analysis of the background noise affecting the photon-pair sources is presented.

\section{Results and discussion} \label{results}

\subsection{Silicon nitride photonic chip fabrication}\label{fab}

The fabrication process started with a 6-inch silicon wafer, over which a first 1.7 $\mu$m silicon oxide (TEOS, tetraethyl orthosilicate) layer was deposited via LPCVD. The wafers were then annealed at 800$^{\circ}$C for 1 h to stabilize the oxide layer, which acts as bottom cladding for the waveguides. On top of it, a 140 nm SiN film was deposited using LPCVD at 770$^{\circ}$C, resulting in a nearly stoichiometric film with a refractive index $1.989$ at 780 nm \cite{Sanna2024_1}. Next, the waveguide structures were defined by photoresist patterning using i-line stepper lithography, and the patterns were transferred to the SiN layer using inductively-coupled-plasma reactive ion etching (ICP-RIE).  Following the etching, a second annealing at 975$^{\circ}$C for 1 hour in an N$_2$ environment was performed on wafers, to promote the outgassing of residual H$_2$ in the deposited layers and improve the optical quality of the SiN film. The top cladding for the waveguides was realized by an LPCVD deposition of 1.3 µm of borophosphosilicate glass (BPSG), followed by a last annealing at 925$^{\circ}$C for 1.5 hours to partially planarize the step features. Finally, the chip boundaries and the waveguides facets were defined by RIE of the dielectric multilayer and a 160 µm deep etch into the silicon substrate through a Bosch process. The fabricated wafers were diced and chips prepared for further characterization.

The resulting 650 x 140 nm$^2$ waveguide cross-section was designed and fabricated to support single-mode light propagation in TE or TM polarization at 780 nm.
TE single-mode operation was actually chosen for experiments to maximize the nonlinear light-matter interaction process.
In a previous work \cite{Sanna2024_1}, linear transmission measurements on waveguides of different lengths were carried out using an experimental setup based on a supercontinuum laser source (FYLA SCT500), that allowed to perform a characterization over a wide spectral interval ranging from 650 nm to 850 nm. At 780 nm, propagation loss (PL) is ($2.3\pm0.1$) dB/cm, while coupling loss (CL) is ($7.8\pm0.4$) dB/facet.
PLs are more than twice larger than best results reported at these wavelengths \cite{Smith2023}, which can be attributed to different sorts of roughness induced at different levels during the fabrication process (film deposition, lithography, etching). These PLs are not a fundamental material limit and therefore can be improved by process optimization. CLs are also about twice what is typically reported as best results for edge couplers using inverse tapers. Indeed, in our case, edge coupling is implemented by means of direct tapers for technological reasons (see \cite{Sanna2024_1} for details).

\subsection{Experimental setup}
\begin{figure}[h!]
    \centering
    \includegraphics[width=1\linewidth]{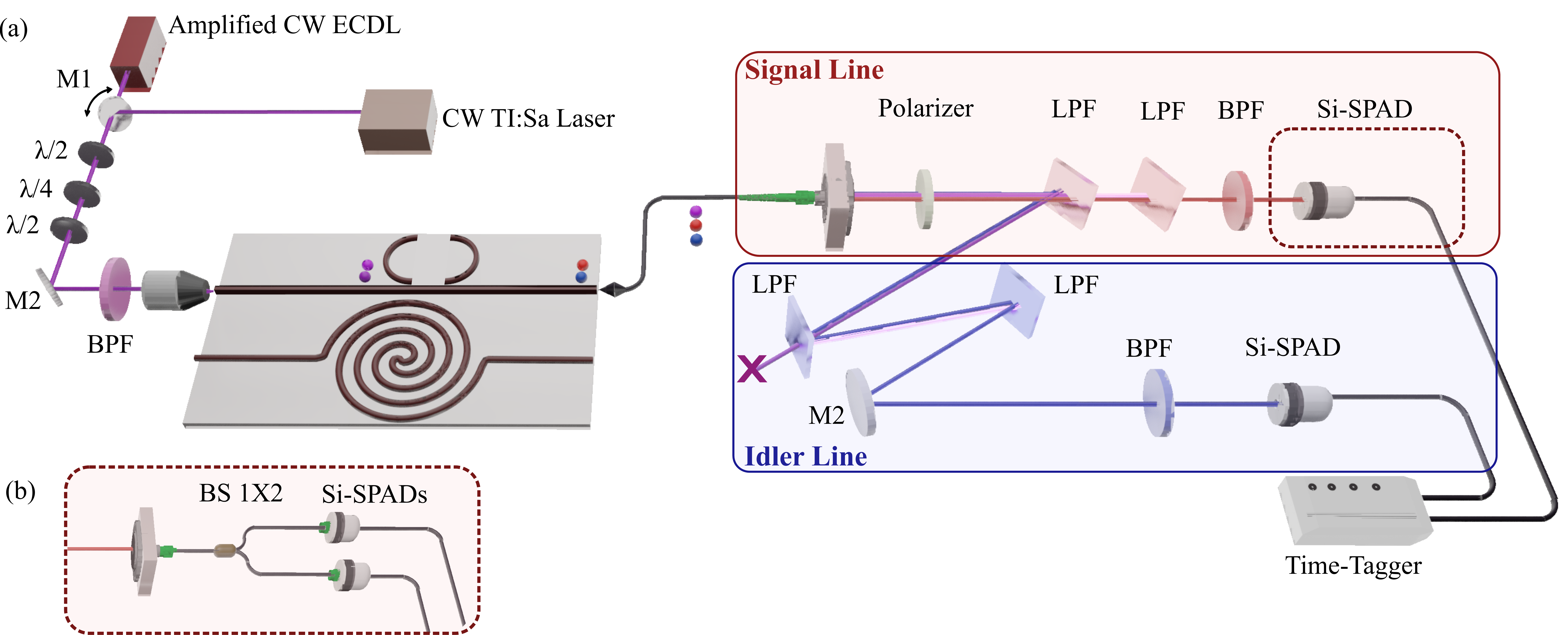}
    \caption{(a) Sketch of the experimental setup used for nonlinear light generation measurements. Starting from top-left, an external cavity diode laser (ECDL) and a Ti:sapphire laser, selected by means of a flipping mirror M1 are used as pump beam for a racetrack microresonator and a spiral waveguide, respectively. Standard set of waveplates ($\lambda/2$, $\lambda/4$) to control the pump beam polarization state. M2: gold mirror. BPF: set of band-pass filters (see main text). Focusing objective; SiN chip with micro-racetrack and spiral waveguide devices; light collection via a tapered lensed fiber coupled to a fibered polarization controller and subsequently a fiber-port sending light as a collimated beam to free-space, where signal and idler beams, depicted respectively in red and blue, are spatially separated by means of long-wavelength pass filters (LPF, see main text), spectrally selected using a BPF for noise reduction, and detected by silicon single-photon avalanche diodes (Si-SPADs), whose electrical output signals are sent to a fast electronics for detection events recording (Time-Tagger). (b) Implementation of a fibered HBT interferometer at the end of the Signal Line to measure $g_h^2(0)$ on the signal beam upon heralding from the idler beam. From left to right: fiber-coupling of the signal beam from free-space; 1x2 50/50 fiber splitter (BS 1x2); 2 fiber-coupled Si-SPADs.}
    \label{setup}
\end{figure}
A scheme of the experimental setup employed for measurements of the nonlinear generation of quantum light as well as of the transmission spectra of micro-racetrack resonances is shown in Figure \ref{setup}(a). The laser source, used to pump the SFWM-based sources, can be either a (quasi) CW Ti:sapphire laser (Tsunami by Spectra Physics) or a CW tunable external cavity diode laser (ECDL) followed by a fiber-pigtailed semiconductor optical amplifier (a master-slave configuration by LEOS Solutions). The former is capable to deliver on-chip powers exceeding 20 mW with a spectral width of 200 pm, which makes it suitable to pump spiral waveguides, but makes it unsuitable for coupling light to high-quality resonances, whose linewidth is of the order of 20 pm. The latter can achieve only about 10 mW of on-chip optical power, but with a linewidth smaller than 100 kHz around 780 nm, which makes it ideal to be used as a pump beam for high-quality resonators. In general, two features of the pump laser have to be controlled before it is coupled to the chip: its polarization state and spectrum. The pump laser polarization state needs to be maximally overlapped with that of the on-chip guided mode, and this is achieved by a set of two half-wave plates together with a quarter-wave plate. Subsequently, a polarizing beam splitter cube transmitting TE-polarized light is added to send laser light to a wavelength meter (Bristol Instruments 721, not shown in Figure \ref{setup}(a)) used for real time monitoring of the laser wavelength, e.g. during fine tuning of the cavity length for carrying out transmission measurements of the racetrack resonances. The pump laser spectrum has to be cleaned up from any optical noise (e.g. amplified spontaneous emission, Raman scattering from optical fibers) at wavelengths where the SFWM process will generate light on-chip, and this is accomplished by a set of 3 suitably tuned narrow band-pass filters (BPF in Figure \ref{setup}(a), corresponding to 785 MaxLine$^{TM}$ by Semrock) nominally providing more than 80 dB of attenuation at the signal wavelength and more than 110 dB of attenuation at the idler wavelength. On-chip light injection is performed using an objective (60X, NA 0.85). This is mounted on a 3-axis translation stage with added piezo-actuation, to avoid the addition of any other noise, e.g Raman, that could be generated even in a short optical fiber length because of the relatively high optical powers used. At the output, the light collected from the chip, comprising residual pump photons together with generated signal and idler twin beams, is collected by a tapered lensed fiber, mounted on another 3-axis piezo-actuated stage, and sent to a 90:10 fiber beam splitter where 10\% is routed to a photodiode for power monitor purposes (not shown in Figure \ref{setup}(a)) and the rest 90\%, after passing through a fiber-based polarization controller, is coupled to free-space for single-photon detection. This part, sketched on the right side of Figure \ref{setup}(a), is the most critical and sensitive one of the setup with respect to optical alignment and environmental noise, respectively, reasons for which it is accurately protected in a box with opaque walls. This is where residual pump light is attenuated as much as possible while signal and idler photons are spatially separated. This is achieved by means of 4 interference-based long-wavelength pass sharp-edge filters (LPF, 785 nm Verona$^{TM}$ by Semrock), 2 operated in transmission on the signal beam and 2 in reflection on the idler beam. Each pair of filters is angle-tuned: the former to provide an attenuation $>100$ dB at the pump and idler wavelengths, while the latter to provide an attenuation of at least 50 dB at the pump and signal wavelengths.
Finally, a few mirrors are used to direct the two collimated light beams onto two Si single-photon avalanche diodes (Si-SPADs, model SPCM-AQRH by Excellitas Technologies), one for signal and one for idler photons, in front of which an additional narrow BPF is placed to minimize the impact of Raman noise and a 50 mm lens to focus light onto the SPAD active area. Electrical signals generated by the detectors after single-photon detection events are registered by a fast electronics used for signal-idler coincidence counts (CC) measurements (Time Tagger 20 by Swabian Instruments, time resolution 50 ps). This detection method turns out to be crucial in experiments with SiN integrated sources at near-visible wavelengths to distinguish genuine photon pairs from uncorrelated noise photons \cite{Cernansky2018}, and thus measuring the source's pairs generation rate:
\begin{equation} \label{PGR}
    PGR = \frac{CC}{\eta_S \eta_I \mathbb{T}},
\end{equation}
where $\eta_{S}$ and $\eta_{I}$ are coefficients accounting for the collection efficiency of signal and idler detection line, respectively, while $\mathbb{T}$ is the integration time. At the signal and idler wavelengths of the nonlinear generation experiments presented in Sections \ref{sec_spiral} and \ref{sec_ring}, the values of the collection efficiencies are $\eta_{S}=-17\pm2$ dB and $\eta_{I}=-21\pm2$ dB, respectively. Raw coincidence measurements result in a histogram plot with the number of occurrences as a function of signal-idler single-photon detection time delay: in a suitably chosen coincidence time window $\Delta\tau_c$ around zero delay (the histogram peak), the histogram bins contain both contributions from correlated photon pairs and uncorrelated noise (accidental counts $AC$). This allows to define a coincidence-to-accidental ratio of the source as:

\begin{equation} \label{CAR}
    CAR = \frac{CC}{AC} = \frac{C^{(SI)}_{tot} - C^{(SI)}_{acc}}{C^{(SI)}_{acc}},
\end{equation}
where $AC$ are estimated as the average number of counts over a time window of the same $\Delta\tau_c$ duration away from the peak ($C^{(SI)}_{acc}$) by virtue of their uniformity. $C^{(SI)}_{acc}$ are also subtracted from the total number of signal-idler ($SI$) coincidence counts within the histogram peak ($C^{(SI)}_{tot}$) to obtain the actual $CC$. $AC$ result from accidental concurrent detection events (with a rate $R_S$ for signal and $R_I$ for idler) scaling linearly (leaking pump photons, Raman scattering or residual photoluminescence) or nonlinearly with the pump power (single photons generated via SFWM that lost their twin photon), plus an offset related to dark counts at the SPADs:
\begin{equation} \label{AC}
    AC = R_S R_I \Delta\tau_c
\end{equation}
\begin{equation} \label{singles}
    R_x = a_xP_P^2 + b_xP_P + c_x ,
\end{equation}
with $x = \{S,I\}$ and $P_P$ is the pump power.

Finally, as it is shown in Figure \ref{setup}(b), the Si-SPAD of the signal detection line can be replaced by two fiber-coupled Si-SPADs connected at the two output ports of a 50:50 fiber splitter: This implements a Hanbury Brown and Twiss (HBT) intensity interferometer used to measure $g_h^2(0)$, the second order autocorrelation function of the signal beam upon heralding from the idler beam. $g_h^2(0)<0.5$ assess the single-photon character of the source. Called $A$ and $B$ the two Si-SPAD of the HBT and $I$ the idler detector, the zero delay heralded intensity autocorrelation is measured as \cite{Signorini2020}
\begin{equation}
    g_h^{(2)}(0) = \frac{g^{(2)}_{ABI}(0)}{g^{(2)}_{BI}(0)} = \frac{C^{(ABI)}_{tot}}{C^{(ABI)}_{acc}} \frac{C^{(BI)}_{acc}}{C^{(BI)}_{tot}},
\end{equation}
which requires triple coincidence events with signal detectors $A$ and $B$ clicking at the same time as idler detector $I$. In the experiments, $g_h^2(0)$ measurements were carried out with active temperature stabilization of the chip via a Peltier cell and a PID regulator, due to the required long integration times.

\subsection{Spiral waveguide}\label{sec_spiral}

\begin{figure}[h!]
    \centering
    \includegraphics[width=1\linewidth]{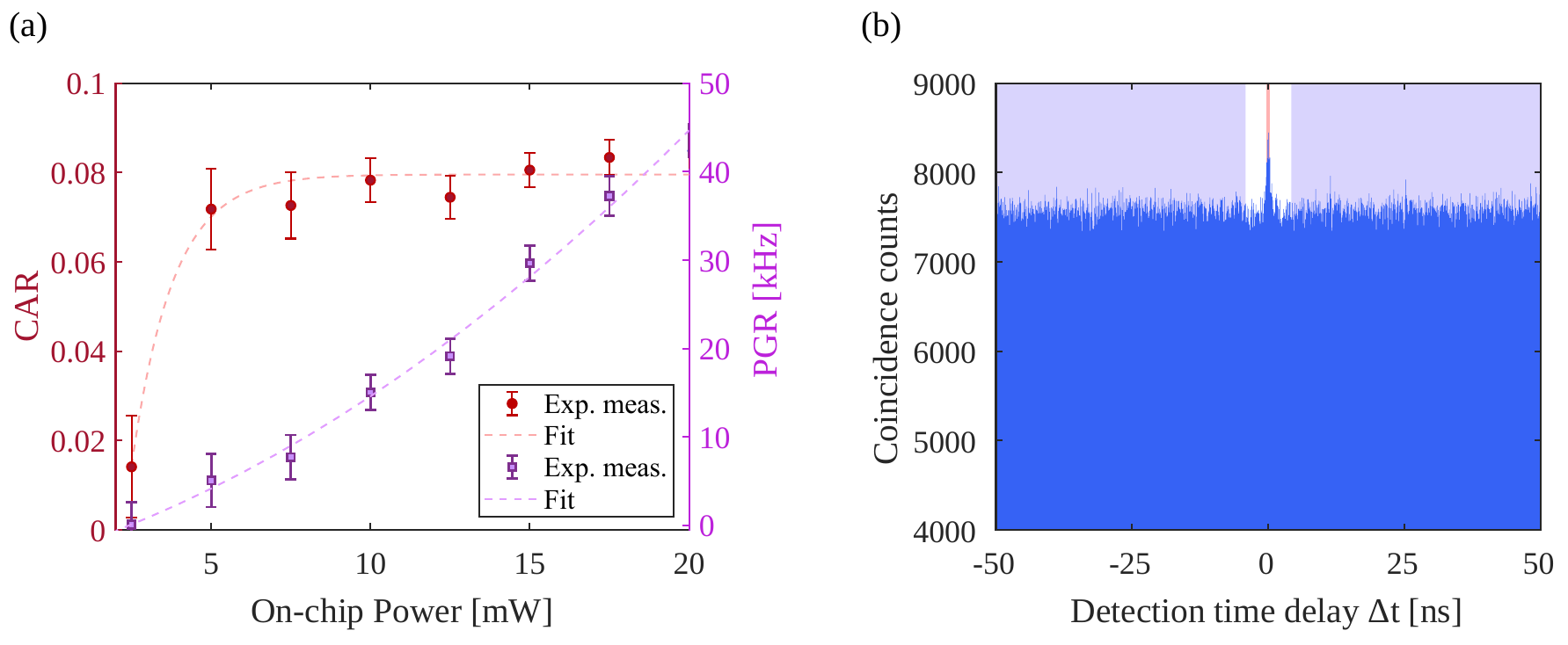}
    \caption{Results of photon pair generation measurements from a 1.5 cm-long SiN spiral waveguide. (a) $CAR$ value (red circles, left y-axis) and on-chip PGR (violet squares, right y-axis) as a function of the on-chip pump power. Dashed lines are the results of data fitting according to equations \eref{PGR}-\eref{singles}. (b) Histogram of the coincidence counts as a function of the time delay between the signal and idler photon detection events, for the maximum pump power of $(17.50\pm1.23)$ mW, with integration time $\mathbb{T}=337$ s. The histogram is built on coincidence bins (blue bars) of 50 ps. The coincidence window $\Delta\tau_c=550$ ps is highlighted in red within the coincidence peak, while the regions from which accidental counts are taken are shaded in blue.}
    \label{WG_CAR_PGR_hist}
\end{figure}

Nonlinear measurements to characterize the generation of photon pairs via SFWM were carried out on a 1.5 cm long spiral waveguide. The Ti:sapphire pump laser was tuned at 781 nm to conveniently fit with the filters employed in preparation, while the filters in the signal and idler detection lines were tuned to detect photons generated at about 3.6 nm away from the pump wavelength. Coincidence measurements used 50 ps time bins, $\Delta \tau_c = 550$ ps and a time window for the histogram of 100 ns. Measurement results of $PGR$ and $CAR$ as a function of the pump power are plot in Figure \ref{WG_CAR_PGR_hist}(a), on right and left axis, respectively. $PGR$ data, acquired for on-chip pump powers between 1 mW and 17.5 mW, are well fitted by a theoretical quadratic power law, as expected for SFWM, and show a maximum value of ca. 37.5 kHz on-chip. The $CAR$ data grow by being well fitted by theoretical relations too (Eq. \ref{CAR}), resulting however in a maximum value of $(0.082\pm0.001)$. This very small value is consistent with the corresponding histogram of coincidences shown in Figure \ref{WG_CAR_PGR_hist}(b), where a small peak clearly appears on a large background noise. This result turns out to be largely dominated by residual pump photons from the laser source that could not be filtered by our setup. We could conclude this by comparing numerical estimates of the residual pump power at the SPADs (taking into account how the light emitted from the laser source at the signal and idler wavelengths, see Figure \ref{appendix0}(a) in \ref{app}, is transmitted through the entire experimental setup) with the maximum optical power associated to the coincidence counts measured at the SPADs. The maximum power of the generated photon pairs measured at the SPADs results to be about 20 times smaller than the residual pump power at the signal SPAD and 6 orders of magnitude smaller than the residual pump power at the idler SPAD. Therefore, in the case of the waveguide source, we can safely conclude that photoluminescence or Raman noise from the material have no relevance. The low $PGR$ as well as the high level of pump noise affecting this source do not make it possible to perform a $g_h^{(2)}(0)$ measurement. Nevertheless, these are the first results of photon pairs generation at near-visible wavelengths from a SiN spiral waveguide ever reported so far.



\subsection{Racetrack microresonator}\label{sec_ring}

\begin{figure}[h!]
    \centering
    \includegraphics[width=1\linewidth]{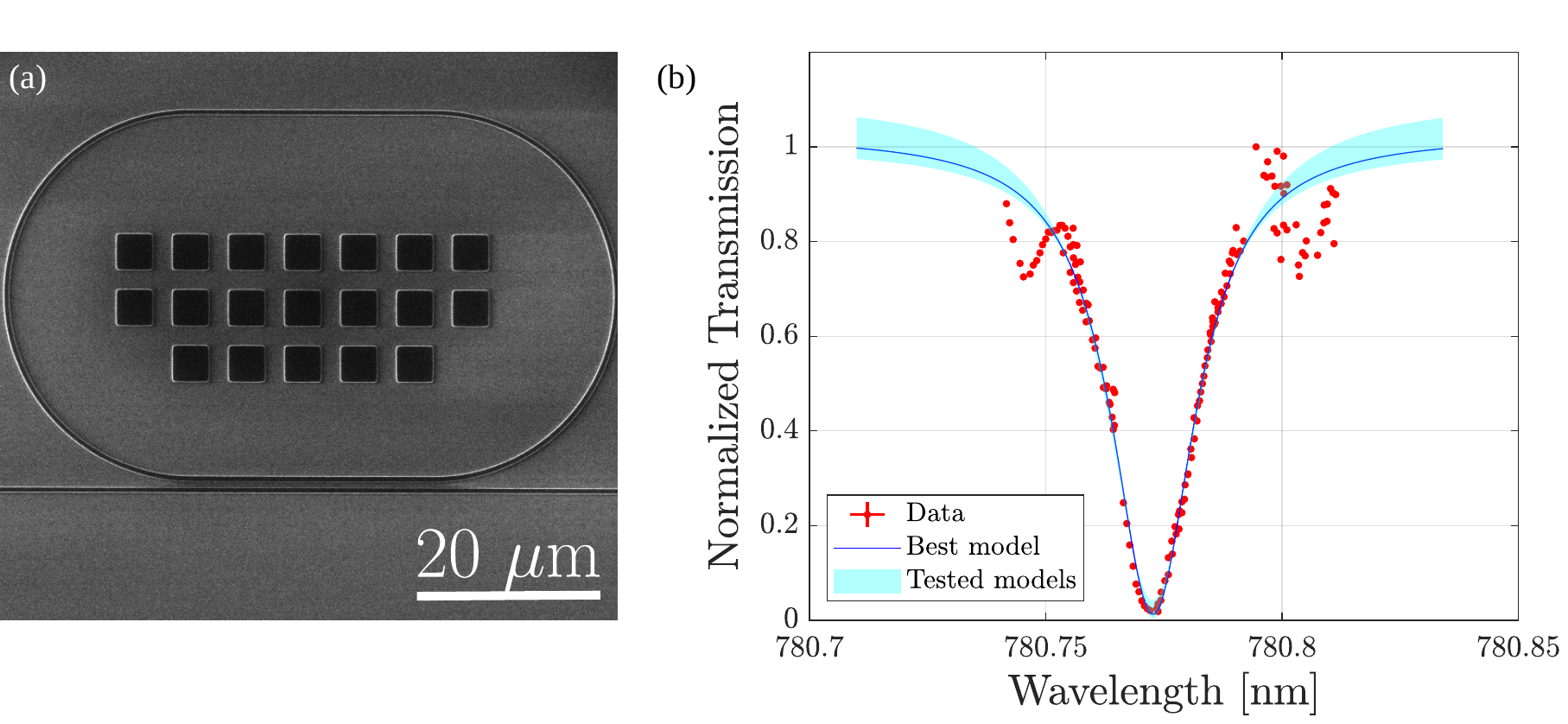}
    \caption{(a) SEM micrograph of a 20 $\mu$m-radius SiN racetrack resonator in all-pass filter configuration similar to the one measured in our experiments. (b) Transmission spectrum of the 20 $\mu$m-radius racetrack studied in this work: experimental data points (red circles), added Lorentzian models (cyan shaded region), best fitting model (blue line).}
    \label{ring}
\end{figure}

\begin{figure}[h!]
    \centering
    \includegraphics[width=1\linewidth]{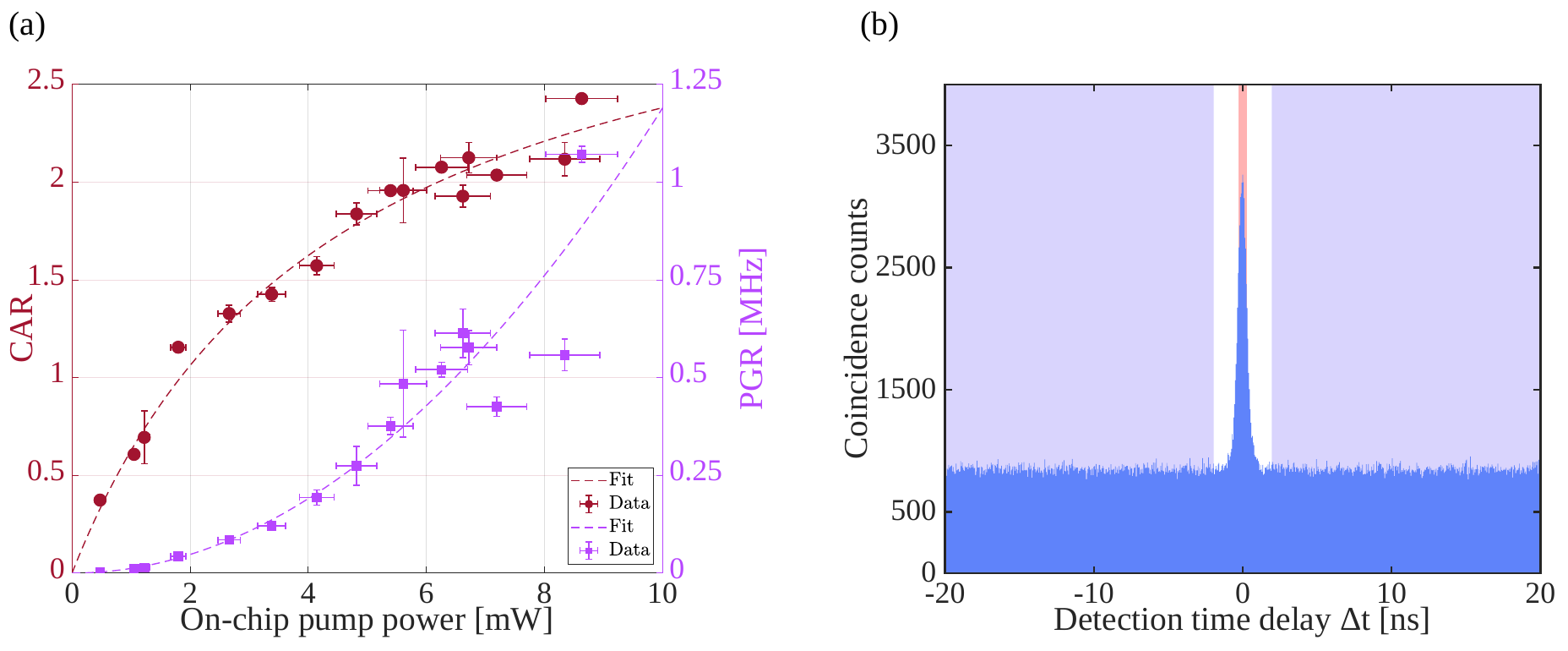}
    \caption{Results of photon pair generation measurements from the 20 $\mu$m-radius SiN racetrack resonator investigated in this work. (a) CAR value (red circles, left y-axis) and on-chip PGR (violet squares, right y-axis) as a function of the on-chip pump power. Dashed lines are the results of data fitting according to equations \eref{PGR}-\eref{singles}. (b) Histogram of the coincidence counts as a function of the time delay between the signal and idler photon detection events, for the maximum pump power of $(8.63\pm0.61)$ mW, with integration time $\mathbb{T}=135$ s. The histogram is built on coincidence bins (blue bars) of 50 ps. The coincidence window $\Delta\tau_c=550$ ps is highlighted in red within the coincidence peak, while the regions from which accidental counts are taken are shaded in blue.}
    \label{Ring_CAR_PGR_singles_hist}
\end{figure}

Racetrack microresonators in all-pass filter configuration were fabricated with the same waveguide cross-section used for spiral waveguides. An SEM picture of a 20 $\mu$m-radius SiN racetrack similar to the one used in this work is shown in Figure \ref{ring}(a). The resonator reported in this work has a radius of 20 $\mu$m and the length of the directional coupler is 27.5 $\mu$m, resulting in a free spectral range of about 1.77 nm and critical coupling regime for a bus-racetrack coupling distance of 600~nm. A resonance mode centred at 780.77 nm was chosen as pump mode, for convenience. Second nearest-neighbouring resonance modes about 3.5 nm away from the pump were selected for measuring the generated signal and idler photon pairs by angle-tuning the filters in the signal and idler detection lines of the setup (see Figure \ref{setup}(a)). The choice of the resonance modes comes as a compromise between moving away from the pump mode wavelength for less noise and remaining within the phase matching bandwidth of the SFWM process for the highest efficiency. Prior to nonlinear measurements, the chosen pump resonance was characterized using a tunable CW amplified diode laser at the input combined with a photodiode connected at the output of the chip, thus measuring the transmitted optical power. To minimize any possible resonance distortion, the laser power was kept as low as possible while still maintaining the optical power at the output of the chip above the noise floor of the photodiode even when fully on resonance (i.e. maximum attenuation). The scanning of the laser wavelength was done by means of the piezoelectric fine tuning of its cavity length, providing a sub-picometer wavelength resolution over a mode-hop free tuning range of about 10 pm. For this reason, the resonance could be measured only by stitching together multiple patches of data, accessed by mechanically rotating the interference filter present in the laser cavity. This was done paying attention to collect data at already sampled wavelengths (overlapping patches), in order to be able to compensate for any possible mechanical drift in the setup. This procedure was deemed sufficiently reliable only for a relatively short time, reason for which only a wavelength interval of about 70 pm could be sampled overall, as it can be seen in Figure \ref{ring}(b). The knowledge of the Lorentzian transmission resonance lineshape was exploited to add to the experimental data (red dots) the tails of the mode in the form of models (cyan shaded region) tested by the fitting procedure, that selected the best one yielding the smallest RMS error (blue line). This allowed us to extract a loaded quality factor Q of $(36.5 \pm 3.3) \times 10^3$ and an extinction ratio of $(19 \pm 1)$ dB, thus assessing the high quality of the resonating structure and a coupling regime reasonably close to critical coupling. To generate photon pairs via SFWM in our experiment, this mode was pumped to use the signal and idler resonances centred at 784.35 nm and 777.28 nm, respectively. CC measurements were carried out by using the same experimental parameters as for the spiral waveguide. $PGR$ data obtained via Equation (\ref{PGR}) are plotted in Figure \ref{Ring_CAR_PGR_singles_hist}(a) as a function of the corresponding on-chip pump powers in the 0-10 mW interval (limited by the maximum power provided by the pump laser): within error bars, they are fitted quite well by the SFWM equation featuring a quadratic power dependence, and they show a maximum value of $1.07\pm0.02$ MHz. The $CAR$ data as well (Figure \ref{Ring_CAR_PGR_singles_hist}(a)) feature a growth behaviour which is quite well fitted by the theory, reaching a maximum value of $2.43\pm0.02$. Even if this $CAR$ value will require a significant improvement for useful applications, our result is comparable with the one reported by \cite{Cernansky2018}. In particular, the linear dependence of the count rate of the filtered signal and idler photons shown in Figure \ref{appendix0}(d) of the \ref{app} confirms that the strongest contribution coming from the racetrack resonator is related to the detection of uncorrelated photons, whose origin can either be the pump laser or the material. From our numerical estimates of the transmission of the entire experimental setup, we have found out that the maximum power of the generated photon pairs is almost 2 orders of magnitude larger than the residual pump power at the signal SPAD, but about 2.5 orders of magnitude smaller than the residual pump power at the idler SPAD, that qualitatively agrees with the measured $CAR$. Although the noise coming from pump photons is still present in this case, attention should be paid also to the one coming from the material itself. This material noise  can have two origins: (i) residual photoluminescence from some impurities in the material; (ii) spectrally-broad spontaneous Raman scattering, as suggested by micro-Raman experiments enhanced by SiN waveguides \cite{Dhakal2017} and by previous SFWM experiments in a SiN microring \cite{Cernansky2018}. An attempt to clarify the relative relevance of the two contributions in our material is provided in \ref{app}, where we report on waveguide-enhanced micro-Raman spectra from our SiN waveguides. Eventually, we conclude that, also for the micro-racetrack experiments, the major noise source remains the pump laser.
Nevertheless, the performance of the racetrack-based source allowed us to measure $g_h^{(2)}(0)$. This was carried out choosing an on-chip optical power of $5.5\pm0.1$ mW, representing a compromise between signal-to-noise ratio of the photon pairs source and stability of the CW pump laser, affected by mode-hopping phenomena. As the measurement of $g_h^{(2)}$ relies on less frequent triple coincidence events and the source was operated at only $CAR \simeq 1.9$, a real-time alignment automation routine based on a closed feedback control loop was initially set-up to compensate for the mechanical drift of the two 3-axis piezo-actuated stages and to act on the piezoelectric fine-tuning control of the pump laser cavity length. These automations allowed to extend the integration time to several continuous hours. However there were still mode jumps of the laser cavity frequently interrupting the measurement prematurely, thus leading to large uncertainties on the obtained $g_h^{(2)}(0)$. Therefore, instead of looking for the measurement with the longest integration time, the best data acquisition strategy turned out to be the one of collecting, for each integration run, the best subset of saved data, namely the one characterized by the highest value of $CAR$, and merge them together in the order of decreasing $CAR$. This procedure led to $g_h^{(2)}(0) = 0.71\pm0.03$. This value represents a clear indication of the anti-bunching behaviour of our racetrack-based photon source, which is very close to deliver pure single photons. Indeed, the single-photon threshold is given by $g_h^{(2)}(0) < 0.5$ \cite{Signorini2020}, which our source does not satisfy due to the presence of a strong background of uncorrelated bunched light (see the above discussion).

\section{Conclusion}\label{concl}

In this work, we report on the performances of photon pair sources integrated in silicon nitride waveguiding structures to deliver heralded single photons in the near-visible spectral range (around 780 nm). This is of interest for the development of integrated quantum photonic hardware with on-chip room-temperature single-photon avalanche diodes (Si-based) as well as for the realization of atom-based integrated quantum memory devices and for satellite-based quantum communications. Two different structures fabricated on the same chip, with the same waveguide cross-section, and measured with the same setup have been characterized: a 1.5 cm long spiral waveguide, and a 20 $\mu$m radius racetrack resonator in all-pass filter configuration. The spiral waveguide features a maximum on-chip pair generation rate of about $40$ kHz with a very poor signal-to-noise ratio, quantified by a value of $CAR\simeq0.08$. Despite this low $CAR$ value, due to a strong noise coming from the pump laser, we stress that this is the first report in the literature of such a structure at near-visible wavelengths. The racetrack-based source features instead a MHz-level on-chip pair generation rate with a $CAR\simeq2$. These results clearly reflect the effect of the field enhancement due to the resonant structure, as it can be clearly seen from the comparison of Figure \ref{Ring_CAR_PGR_singles_hist}(b) with Figure \ref{WG_CAR_PGR_hist}(b), showing the coincidence histogram at maximum pump power for the micro-racetrack and the spiral waveguide, respectively. In this regard, it is interesting to draw a comparison at equal pump power, e.g. at 5 mW, where the micro-racetrack, featuring a footprint two orders of magnitude smaller than the spiral waveguide, is about 60 times brighter, and its $CAR$ is about 26 times larger. The improvement in signal-to-noise ratio, and not only in rate, follows from the fact that the SFWM process is resonantly enhanced as $Q^3$, whereas the residual pump light transmitted by the filtering stages and any possible non-resonant material background are not. The performances of our racetrack-based source are comparable with those of a thicker silicon nitride structure studied in \cite{Cernansky2018} at the same wavelengths: despite considerable differences in waveguide cross-section and resonances quality factor between the two devices, both feature MHz-level rate of photon pairs and a $CAR$ of a few units. In addition, the $PGR$ data here reported are compatible with a value of the nonlinear refractive index of our LPCVD-grown SiN around 780 nm which is of the same order of magnitude as the value reported in the literature in the NIR ($n_2 \simeq 2 \cdot 10^{-19}$ m$^2$/W at C-band wavelengths \cite{Ikeda2008,Kruckel2017,Lacava2017}) and used in \cite{Cernansky2018}. 
Finally, in addition to what reported in \cite{Cernansky2018}, in our experiments we also characterize the nonclassical statistics of the signal photons as they are heralded by their idler twins, resulting in $g_h^{(2)}(0) = 0.71\pm0.03$. The fact that the source cannot reach a true single photon regime is again due to the strong background noise. Having measured a clear anti-bunching behaviour is anyway a promising result for future improved devices accompanied by a better filtering of the pump, to obtain a larger $CAR$ and a smaller $g_h^{(2)}(0)$, thus making the source actually exploitable for on-chip quantum experiments.

\ack 

This work was supported by EC within the Horizon 2020 project EPIQUS (grant 899368) and by Q@TN, the joint lab between University of Trento, FBK-Fondazione Bruno Kessler, INFN-National Institute for Nuclear Physics and CNR-National Research Council and financed by PAT-Provincia Autonoma di Trento. We acknowledge Paolo Bettotti for preliminary micro-Raman spectral measurements.

\appendix
\section{Background noise analysis}
\label{app}

\begin{figure}[h!]
    \centering
    \includegraphics[width=1\linewidth]{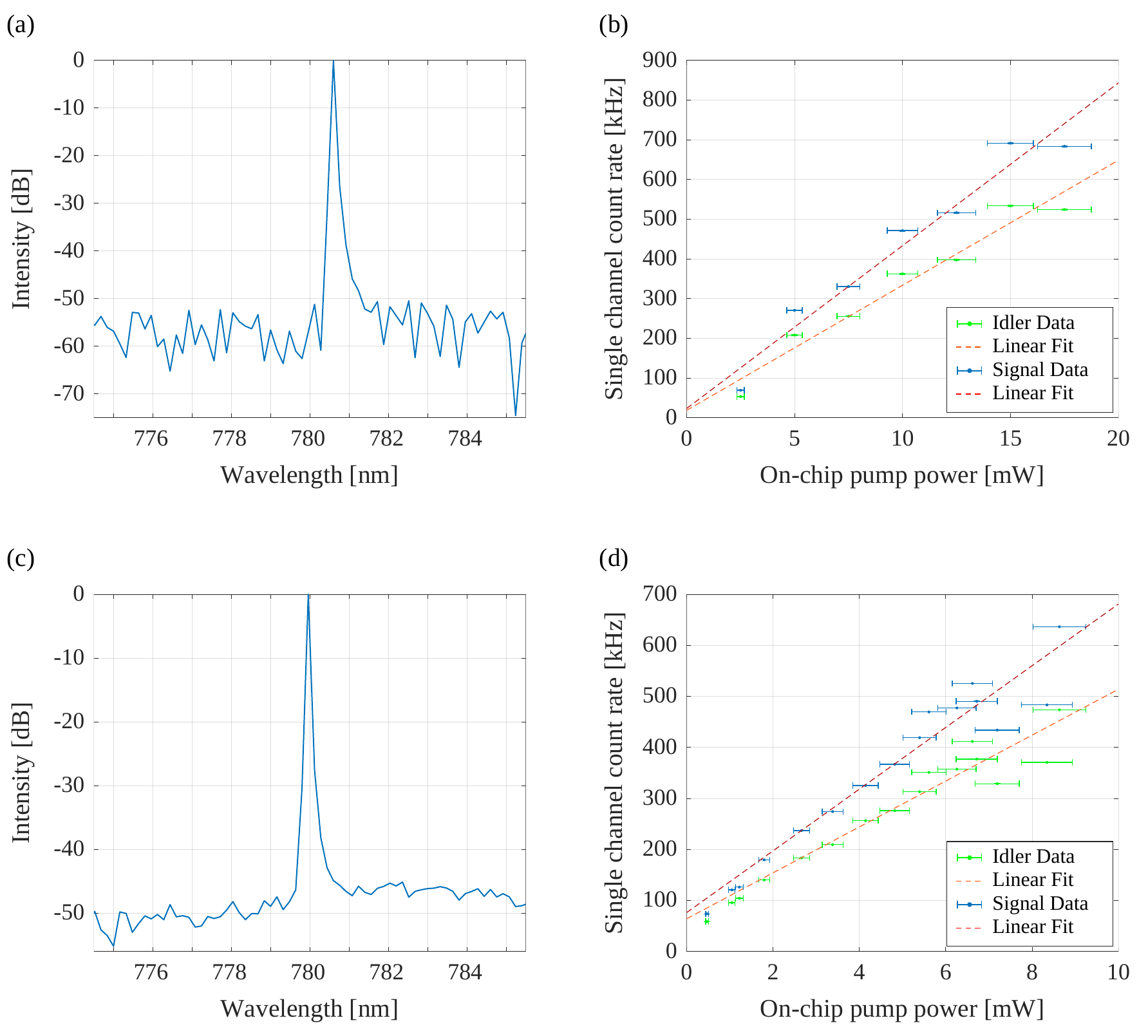}
    \caption{Output spectrum of (a) the Ti:sapphire pump laser and (c) the amplified ECDL pump source, the latter for a high gain of the amplifier. Off-chip signal (blu circles) and idler (green circles) single count rates measured at the different on-chip SFWM pump powers for (b) the spiral waveguide and (d) the racetrack microresonator, accompanied by a linear fit (red dashed line for signal data, orange dashed line for idler data).}
    \label{appendix0}
\end{figure}

Here, we address the physical origins of the background noise that limits the $CAR$ of our experiments. Figure \ref{appendix0} presents the results of the characterization of the ASE noise affecting our pump laser sources (Figure \ref{appendix0}(a), the Ti:sapphire laser by Spectra Physics; Figure \ref{appendix0}(c), the amplified ECDL by LEOS Solutions) together with the off-chip single signal and idler count rates as a function of the on-chip pump power for both the spiral waveguide (Figure \ref{appendix0}(b)) and the micro-racetrack (Figure \ref{appendix0}(d)) experiments. The linear dependence of the single count rates with the pump power clearly shows that the generation process is dominated by uncorrelated linear noise in both experiments. The slightly larger slope of the signal count rates with respect to the idler count rates is due to different losses of the setup at the two wavelengths. In general, the linear fit curves giving a non-zero value for zero pump power is due to the fact that dark counts at the detectors were not subtracted. In particular, the higher offset rate in the micro-racetrack case is further affected by the fact that there are two data points around 8 mW of pump power which were clearly affected by some misalignment issue during the experiment, as it can be also observed in Figure \ref{Ring_CAR_PGR_singles_hist}(a). The pump laser used in SFWM experiments with spiral waveguides features a rejection ratio at the signal and idler wavelengths of at least 50 dB (Figure \ref{appendix0}(a)), while the one used to pump micro-racetracks features an asymmetric rejection ratio of about 47 dB for the signal wavelength and 50 dB for the idler wavelength (Figure \ref{appendix0}(c)), which can be attributed to Raman scattering in the optical fibers of the fiber pigtailed SOA. We take these numbers into account in our numerical estimations of the residual pump photons detected by the SPADs.

\begin{figure}[]
    \centering
    \includegraphics[width=1\linewidth]{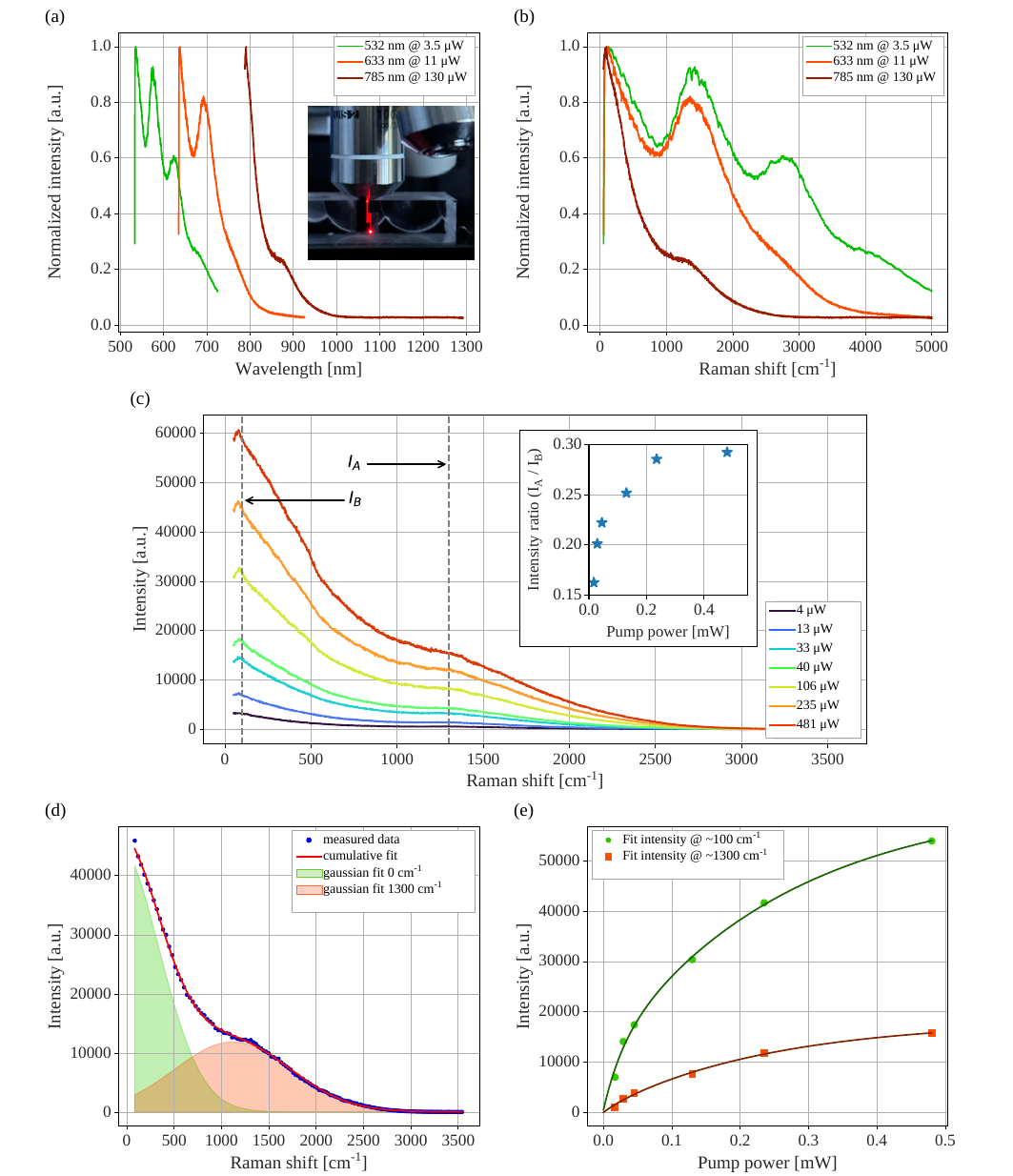}
    \caption{Confocal microscope spectroscopy of the SiN waveguides. A laser beam is injected from a facet of a waveguide using an NA=0.9 microscope objective (see inset in (a)), and the light coming from the waveguide is collected by the same objective and characterized with a spectrometer. Acquired spectra at three different pump laser wavelengths are shown in absolute wavelength (a) and shift from pump wavelength (b). (c) Measured spectra under 785 nm pump laser excitation for increasing pump powers. Inset: ratio between the peak of a Gaussian fit of the spectrum intensity around $1300$ cm$^{-1}$ ($I_A$) and a Gaussian fit close to zero shift evaluated at $85$ cm$^{-1}$ ($I_B$). (d) Example of fitting of a single spectrum with two Gaussian curves. (e) Power dependence of the emitted intensity at $100~cm^{-1}$ shift and at $1300~cm^{-1}$, extracted from the Gaussian fits.}
    \label{appendix1}
\end{figure}

Waveguide-enhanced confocal experiments were carried out to better understand the exact physical origin of uncorrelated photons generated alongside signal-idler correlated photons. This is an issue of greater concern for the SFWM generation process in the racetrack microresonator, while in experiments with spiral waveguides the noise is largely dominated by residual pump laser light (see section \ref{sec_spiral}). The experiments were performed using the LabRAM HR confocal Raman microscope from HORIBA. The pump laser beam was focused onto a waveguide input facet to excite the core material. Measurement was through the same facet by collecting all the backscattered light, including what is generated by the material, thus exploiting a waveguide-enhancement effect (see Figure \ref{appendix1}(a) inset). Three different excitation wavelengths were employed: 532 nm, 633 nm and 785 nm. Representative spectral signals acquired with each excitation laser are shown in Figures \ref{appendix1}(a) and \ref{appendix1}(b), where the normalized collected intensity is plotted as a function of wavelength and Raman shift, respectively.
The steep behavior of each curve at the shortest Raman shifts (up to 80 cm$^{-1}$) and wavelengths is due to the edge of the long wavelength pass filters of the apparatus, used to suppress the pump light. The fast decaying background emission characterizing all the spectra can be attributed to luminescence from the core material. The broad band centered around 1300 cm$^{-1}$ can be attributed to vibrations in the material, as it was already assessed in previous similar experiments \cite{Dhakal2017}. We are less certain about the origin of the band centered at 2800 cm$^{-1}$, which is observed only for the 532 nm excitation. To better understand the origin of the emitted light, especially under pump laser wavelength similar to the one used for the photon pairs generation experiments, confocal Raman measurements under a 785 nm pump laser were repeated at increasing power, ranging from 4~$\mu W$ to 481~$\mu W$. The acquired spectra, Figure \ref{appendix1}(c), show a slow deformation at increasing power, with the band around around 1300 cm$^{-1}$ becoming relatively higher compared to the emission at 100 cm$^{-1}$, as shown in the inset. To estimate the variation of the spectra with the pump power, each spectrum was fitted with two Gaussian functions, the first one centered around zero and the second one centered at 1300 cm$^{-1}$, with an example of the fit result reported in  Figure \ref{appendix1}(d). 
Considering the two Gaussians as representing two different light emission processes, the intensity value of each peak is reported versus the relative power in Figure \ref{appendix1}(e). The relation between emitted intensity and power shows a saturation for both signals at very low pump powers. This behaviour suggests that both emissions can be primarily attributed to photoluminescence coming from the material \cite{VandeHaar21}, since spontaneous Raman scattering is characterized by a linear dependence on the pump power while stimulated Raman scattering by a super-linear dependence \cite{Lisyansky2024,YeYariv}. We observe that the noise eventually coming from SiN waveguides and present within our SFWM band is originating from photoluminescence. However, as this signal shows saturation at pump powers significantly lower than the ones used to generate photon pairs from the same SiN waveguides, we can safely conclude that the uncorrelated photons limiting the CAR of our experiments are primarily coming from the pump laser and not from light-matter interactions happening in the SiN waveguides.


\clearpage

\bibliography{SiN_sources}

\end{document}